\documentclass[%
reprint,
 amsmath,amssymb,
 aps,
prl,
]{revtex4-2}
\usepackage[utf8]{inputenc}
\usepackage[T1]{fontenc}
\usepackage{babel}
\usepackage{fancyhdr}
\usepackage{lipsum}
\usepackage{pgffor}

\usepackage[resetlabels,labeled]{multibib}
\newcites{Main}{Math Readings}
\newcites{App}{Physics Readings}

\usepackage{ifpdf}
\usepackage{graphicx}
\usepackage{color}
\usepackage{lineno}
\usepackage{pslatex}

\usepackage{bm}
\usepackage{amsmath}
\usepackage{amssymb}
\usepackage{amscd}

\setcitestyle{numbers,square}

\begin{document}

%\twocolumn[\hsize\textwidth\columnwidth\hsize\csname @twocolumnfalse\endcsname
\draft

%--------------------TITRE ALTERNATIF
\title{Common Evolution of the Boson Peak in Chemically Distinct Tetrahedral Networks}

\author{S. S. S\o rensen$^{1,*}$, F. Cao$^1$, P. Rasmussen$^1$, J. A. Finkler$^{1}$, M. H. Henningsen$^{1}$, K. Tolborg$^{1}$, M. M. Smedskjaer$^1$, M. Aouane$^2$, D. Bessas$^3$, J. Bulled$^{3,4}$, G. Monaco$^5$\thanks{\color{black}Corresponding author email: soe@bio.aau.dk}}
\affiliation{$^1$Department of Chemistry and Bioscience, Aalborg University, Aalborg, Denmark}

\affiliation{$^2$ISIS Facility, Rutherford Appleton Laboratory, Harwell Oxford, Didcot, Oxfordshire, UK}

\affiliation{$^3$ESRF–The European Synchrotron, CS 40220, 38043 Grenoble Cedex 9, France}

\affiliation{$^4$Department of Materials, ETH Zürich, Vladimir-Prelog-Weg 4, 8093 Zürich, Switzerland}

\affiliation{$^5$University of Padova, Department of Physics and Astronomy `Galileo Galilei', Via F. Marzolo 8, 35131 Padova, Italy}
%\email{soe@bio.aau.dk}
\date{December 16, 2026}%\today}

\begin{abstract}
The boson peak is an excess of low-energy vibrational states often linked to disorder and low density, but its microscopic origin remains debated. To this end, we compare a family of metal–organic framework (MOF) polymorphs with SiO$_2$-polymorphs of similar short-range order topology across crystalline and amorphous structures. We find that despite their distinct chemistries, MOFs and SiO$_2$ share similar relative evolutions of the boson peak. This identifies network connectivity rather than local bonding as key for the evolution of the boson peak across chemically distinct networks.

\end{abstract}

\maketitle

*Corresponding author email: \href{mailto:soe@bio.aau.dk}{soe@bio.aau.dk} 
\\
%\section{Introduction}

The impact of atomic disorder on the physical properties of solids is significant~\cite{gurevich2003anharmonicity,sRuffl2008,fPan2021,szewczyk2024specific}. For example, properties such as heat capacity and thermal conductivity differ in glasses compared to their corresponding crystals, particularly at low temperatures~\cite{refid144Zeller1971,refid150Cahill1992,Kittel1949InterpretationGlasses,lubchenko2003origin}. These property differences when going from the crystalline to the amorphous state appear together with the breakdown of the crystal lattice description and thereby the loss of a well-defined Brillouin zone and a clear classification between acoustic and optical branches otherwise available in the crystalline state~\cite{Chumakov2011,refid147Kittel2004-tj}. A characteristic vibrational feature often enhanced in glassy and disordered solids is the so-called ``boson peak'' (BP)~\cite{refid80Angell2004,elliott1990physics}. The BP is characterized as an excess density of vibrational states, $g(E)$, above the level expected by the Debye model (which predicts $g(E) \propto E^2$) showing itself as a peak in the reduced density of states ($g(E) E^{-2}$). This discrepancy between the density of states predicted by Debye's model and that measured has been a matter of debate for a long time~\cite{phillips1981amorphous,buchenau1984neutron,wischnewski1998sound}, and an approach to investigate this issue has been to study the changes in the BP intensity and position induced by changes in pressure, temperature, or among polymorphs~\cite{niss2007influence,ruffle2010scaling,CHUMAKOV2015126}. However, results have not yet provided a fully unifying picture nor a full microscopic understanding of the vibrations governing the BP~\cite{CHUMAKOV2015126,ding2025unified,refid207Marruzzo2013,parshin2007vibrational,schirmacher1998harmonic,pogna2019tracking,niss2007influence,monaco2006density,monaco2006effect}.

The BP has been argued to originate as the glassy equivalent of the crystalline van Hove singularity (VHS)~\cite{Chumakov2011,ding2025unified} or to arise as a specific disorder-induced feature possibly coexisting with a VHS~\cite{ding2025unified}. In this work, we do not attempt distinguishing between these two scenarios and solely use "BP" to refer to a peak appearing at low-frequency in the reduced density of states ($g(E)E^{-2}$). Experimental studies have proposed relationships between the energy and intensity of the BP and the material's mass density~\cite{Hong2008,Chumakov2014}, Debye energy~\cite{caponi2011effect}, and atomic/mechanical disorder~\cite{refid207Marruzzo2013}. Simultaneously, efforts have been put into understanding the microscopic origin of the BP\@. Apart from its argued relation with VHSs, the BP has been proposed to arise from two-level systems, although no unique structural motif has been established~\cite{parshin2007vibrational,elliott1990physics} or from nanometer-sized heterogeneities in the local elasticity~\cite{schirmacher1998harmonic,refid207Marruzzo2013,pogna2019tracking}. Moreover, discussions of whether the BP can be described solely by transformations of the elastic medium has caused debate~\cite{niss2007influence,monaco2006effect,monaco2006density,Hong2008}. Nonetheless, the BP has been observed in multiple systems of vastly different types of bonding, including inorganic oxides~\cite{Chumakov2014}, organic molecules~\cite{wuttke1995fast}, water~\cite{wang2014boson}, amber~\cite{pogna2019tracking}, and metals~\cite{li2008study}, as well as in materials of varying dimensionality~\cite{tomterud2023observation} and disorder~\cite{Chumakov2014,zhang2021disorder}. 

Despite ongoing debate regarding its microscopic origin, it is well established that increasing disorder and decreasing density systematically alter both the energy and intensity of the boson peak. This is e.g. showcased by several studies where compression is used to study the shift of the BP~\cite{Chumakov2014,niss2007influence,gurevich2005pressure}, effectively preserving short-range chemical order while compressing longer-range network connectivity (and thereby increasing density). More rarely, assessment is performed across different polymorphs. An exception is a study based on crystalline and glassy SiO$_2$ in which pre-compression was used to change the density and thereby decouple the disorder/density effects~\cite{Chumakov2014} while maintaining the short-range [SiO$_4$]-tetrahedral structure. The authors proposed changes of density to be governing the intensity and shifting of the BP/VHS, subsequently backed up by other examples in water, organic-, and metallic glasses~\cite{CHUMAKOV2015126}. What remains unclear is whether the observed trends depend on the specific chemical interactions of the material or constitute a more universal consequence of the network topology. Addressing this question requires an unusual comparison: systems with strongly different chemistry but analogous local connectivity, examined across both crystalline and amorphous states.

\begin{figure*}[!htb]
\includegraphics[width=0.95\textwidth]{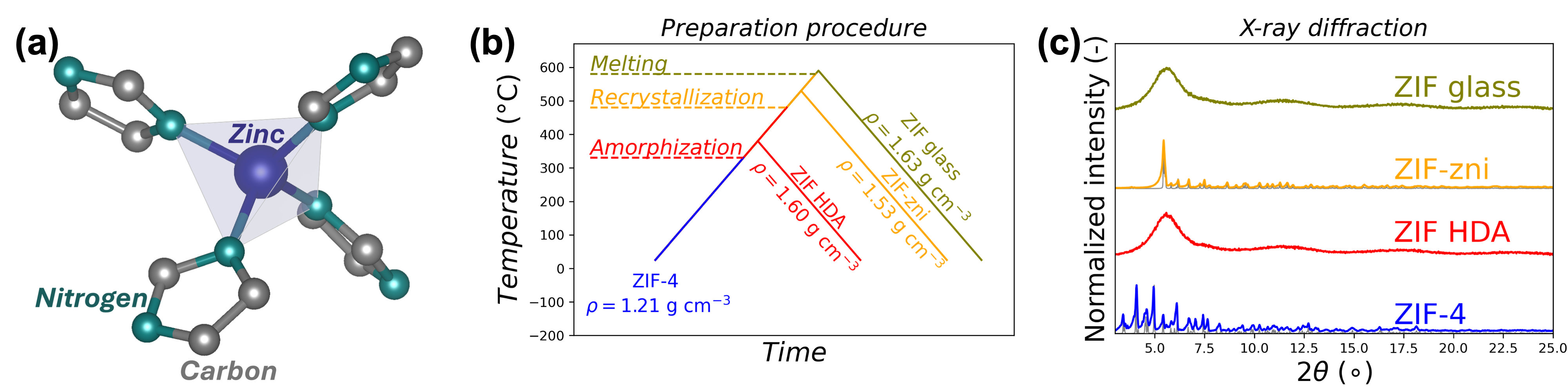}
\caption{(a) Structural depiction of the [Zn-Imidazolate$_4$] tetrahedron which is the main building block of all the studied ZIF polymorphs. Hydrogen atoms are omitted for clarity. (b) Schematic of the temperature procedures used to prepare the high-density amorphous ZIF (ZIF HDA), crystalline ZIF-zni, and  ZIF glass phases from the crystalline ZIF-4 phase, highlighting their corresponding crystallinity and density. (c) X-ray diffraction measurements of the four prepared ZIF materials. ZIF-4 and ZIF-zni crystalline reference phases are plotted in light grey as deposited in the CCDC with deposition numbers 1921025 and 120379, respectively. Spectra are normalized by intensity and shifted vertically for clarity.  Densities in panel (b) are crystallographic densities for crystals as well as densities obtained from simulations for the HDA and glass phases~\cite{refid169Widmer2019,thornton2016porosity}.}\label{fig1}
\end{figure*}

In this Letter, we address this challenge through a family of metal-organic frameworks (MOFs), which are able to both recrystallize and transition to a glass phase with \textit{higher} density than its parent crystal~\cite{refid197Bennett2016}. This is possible while preserving a local tetrahedral building unit mimicking that of well-known inorganic structures, such as SiO$_2$. However, in contrast to the O$^{2-}$ unit found in SiO$_2$, MOFs have large carbon-based anionic molecules linking cations~\cite{Varshneya2013,Park2006ExceptionalFrameworks}. We specifically focus on zeolitic imidazolate frameworks (ZIFs)~\cite{Park2006ExceptionalFrameworks,Furukawa2013TheFrameworks}, which are constructed from tetrahedral zinc atoms connected through coordination bonds to bulky bidentate organic ligands of imidazolate (Im, chemical composition C$_3$N$_2$H$_3^-$, see Fig.~\ref{fig1}a), with a stoichiometry of Zn(Im)$_2$. 

In detail, we prepare the crystalline ZIF-4 phase~\cite{Park2006ExceptionalFrameworks,SM2025}, which upon heat treatment first transitions to a high-density amorphous ZIF (ZIF HDA) phase. Upon further heating, this phase recrystallizes into the crystalline ZIF-zni phase, before melting. Cooling of the molten phase then allows the formation of a ZIF glass different from ZIF HDA (Fig.~\ref{fig1}b,c). All these phases can be stabilized at room temperature and share the basic building units, i.e., tetrahedral Zn connected to four imidazoles (Fig.~\ref{fig1}a)~\cite{Park2006ExceptionalFrameworks,refid197Bennett2016}. Notably, as showcased in Fig.~\ref{fig1}b,c, this creates a unique series of structures with variation in order/disorder (Fig.~\ref{fig1}c) and an increasing density when going from the crystalline to the amorphous state in both ZIF-4$\rightarrow$ZIF HDA and ZIF-zni$\rightarrow$ZIF glass (Fig.~\ref{fig1}b)~\cite{refid197Bennett2016}. In all polymorphs the local tetrahedral Zn[Im$_4$] unit (Fig.~\ref{fig1}a) is preserved~\cite{refid41Bennett2015,Park2006ExceptionalFrameworks,madsen2020ultrahigh}. This unique behavior enables us to disentangle the relative influence of structural disorder, density, and local structure on the evolution of the boson peak and compare it to topologically equivalent inorganic networks.

\textit{Methods} -- Preparation of solvent-free ZIF-4 followed established protocols~\cite{Park2006ExceptionalFrameworks,refid41Bennett2015,refid197Bennett2016}. Subsequent preparation of the ZIF HDA, ZIF-zni, and ZIF glass phases was based on heating ZIF-4 to 380, 530, and 585$^{\circ}$C, respectively, followed by cooling to RT (Fig.~\ref{fig1}b,c)~\cite{zhang2019synthesis,refid197Bennett2016}. Inelastic neutron scattering (INS) experiments were performed at the time-of-flight spectrometer MARI at the ISIS neutron and muon source~\cite{le2023upgrade}. Incident radiation was monochromatized achieving an energy resolution down to $\sim$0.2~meV. Measurements were corrected using an empty sample holder and vanadium. All data processing was performed in MANTID~\cite{arnold2014mantid}. To obtain complementary data and allow further discussion on the microscopic signature of the BP, inelastic x-ray scattering (IXS) and nuclear resonance analysis of inelastic x-ray scattering (NRAIXS) experiments were performed at ID28 and ID14 of the European Synchrotron Radiation Facility (ESRF), respectively. Resolutions down to $\sim$0.15~meV (at ID14 using a recently developed spectrograph approach~\cite{chumakov2019hard}) and $\sim$3~meV (at ID28) were achieved. To obtain further insight into the origin of the low-frequency vibrations, we also performed molecular dynamics (MD) simulations and lattice dynamics calculations using a machine-learning based force field trained explicitly for both ordered and disordered ZIFs~\cite{Du2024}. All simulated and experimental $g(E)$s have been normalized so that $\int_0^{\infty}g(E)\text{d}E=1$. Detailed descriptions of experimental and simulation procedures can be found in the Supplemental Materials~\cite{SM2025}.

\begin{figure*}[t]
\includegraphics[width=0.99\textwidth]{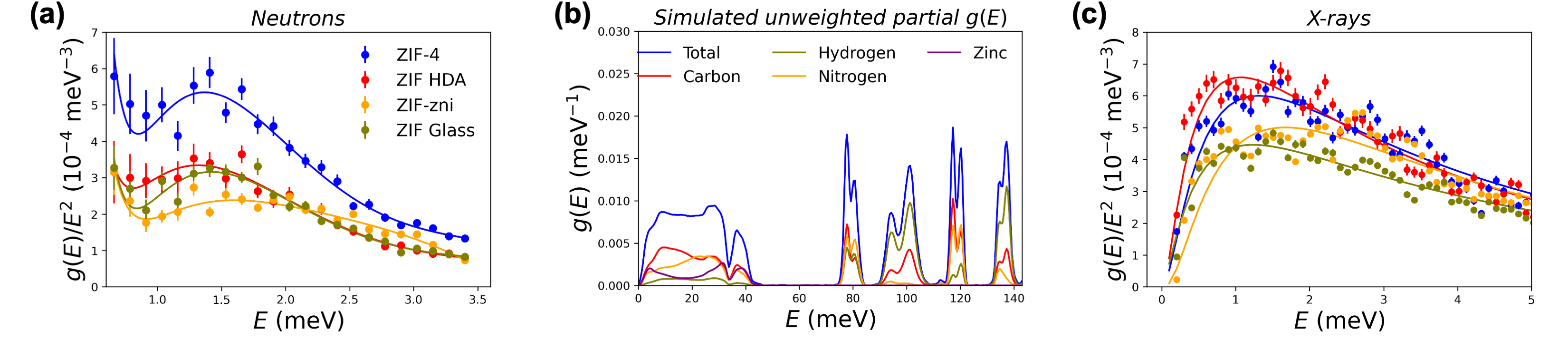}
\caption{\label{fig2} Low frequency reduced neutron/xray-generalized vibrational density of states ($g(E)/ E^2$) from (a) inelastic neutron and (c) x-ray scattering with nuclear resonance analysis experiments. Solid lines represent fits to a polynomial 
%{\textcolor{red}{why not lognormal for the BP here?} 
in (a) and a lognormal function in (c). (b) Low frequency part of the total true (blue) and  partial true density of states ($g({E})$) for all atomic types in a simulated ZIF glass structure. Error bars in (a) and (c) indicate $\pm 1$SD. Note that some error bars are smaller than the marker.}
\end{figure*}

\textit{Results and discussion} --  Using INS, we collected data using an energy of $E=8$~meV in a $Q$-range from 0.2 to 3.5~Å$^{-1}$ (see raw data in Figs.~S1--S4 in the SM~\cite{SM2025}). Correction and integration within these ranges provided the vibrational density of states ($g(E)$), which was then transformed into the reduced density of states ($g(E) E^{-2}$) as shown in Fig.~\ref{fig2}a for all four ZIF polymorphs. We also performed experiments at higher incident $E$ (see Methods in the SM~\cite{SM2025}) and provide an example of a stitched spectrum extending up to 145~meV in Fig.~S5 in the SM~\cite{SM2025}. The low-energy INS data show a pronounced peak in the range of 1--2~meV for all four ZIFs, with the peak energy ($E_\text{BP}$) appearing in the order of $E_\text{BP,ZIF HDA}<E_\text{BP,ZIF-4}<E_\text{BP,ZIF-glass}<E_\text{BP,ZIF-zni}$. These results demonstrate that density alone cannot account for the observed boson-peak evolution. From the simulated partial $g(E)$ of ZIF glass (Fig.~\ref{fig2}b) we infer that low energy vibrations mainly stem from network-forming elements, i.e. Zn, C, and N (total and partial true $g(E)$s are presented in Figs.~S6--7 in the SM~\cite{SM2025}). However, in the x-ray and neutron generalized $g(E)$ (each mode weighted by $w_{i}=\sigma_i M_i ^{-1}$ where $\sigma$ is the scattering cross section and $M$ is the atomic mass)~\cite{onephonon,chumakov2009}, the neutron signal originates mainly from hydrogen ($^1\text{H}$) while for x-rays the low frequency signal contains non-negligible contributions from all species.

We supplemented the performed INS experiments with x-ray scattering measurements. First, we performed IXS at ESRF's ID28 beamline but were unable to quantify the differences in $E_\text{BP}$ due to limited resolution and sample degradation under the X-ray beam (see Supplemental Text in SM~\cite{SM2025}. To overcome the limited resolution of conventional IXS ($\Delta E\sim$3~meV), we performed nuclear x-ray scattering with nuclear resonance analysis (NRAIXS) experiments, implementing a recently developed spectrograph-approach~\cite{chumakov2019hard} to reach a resolution $\sim$0.15~meV (incoming flux$=\sim$$1.2\cdot10^{8}$~ph~s$^{-1}$). We performed these 0.15~meV~NRAIXS measurements at ESRF's ID14 beamline (see SM~\cite{SM2025}). We note how these measurements were performed at room temperature yet that the lower flux ($\times100$) compared to IXS makes crystal degradation negligible. The measurements reveal a low-energy phonon-band extending from $\sim$0-30~meV (Fig.~S8 in the SM~\cite{SM2025}), in agreement with INS (Fig.~S5~\cite{SM2025}). Moreover, from the $\Delta E\sim0.15$~meV NRAIXS measurements (Fig.~S9~\cite{SM2025}), we identify a similar shift of the BP energy as observed using INS (Figs.~\ref{fig2}a,c). 
The close agreement between the INS and NRAIXS experiments suggests that the low frequency phonons are governed by a mixture of contributions from all atom species, as also suggested by lattice dynamics calculations (see Figs.~\ref{fig2}b as well as S6-7,10-11 in the SM~\cite{SM2025}).

\begin{figure}[!b]
\includegraphics[width=0.47\textwidth]{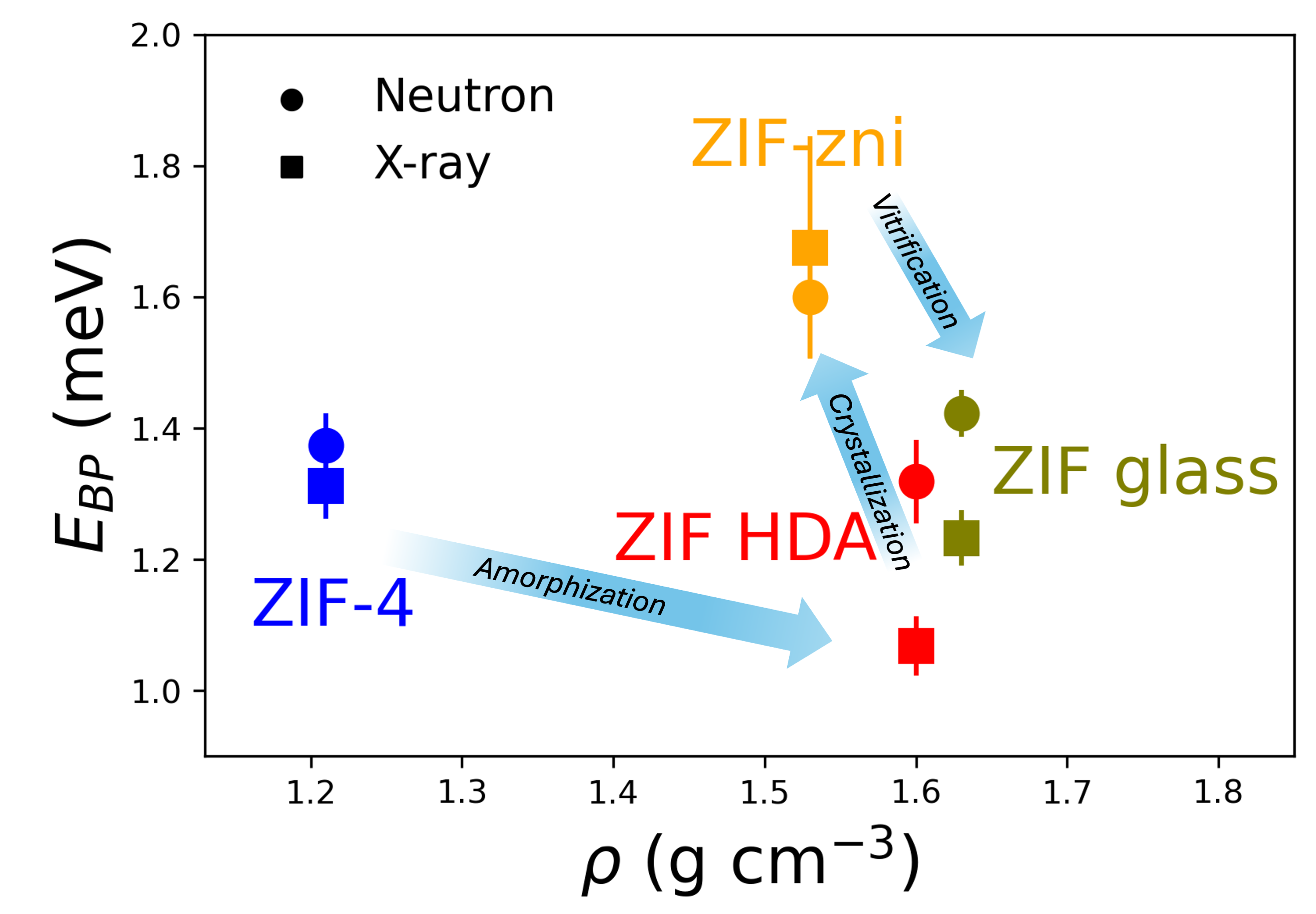}
\caption{\label{fig3} Energy of the boson peak ($E_\text{BP}$) as a function of the density of the four analyzed ZIF polymorphs. Error bars indicate $\pm 1$SD.}
\end{figure}

When the observed $E_{\text{BP}}$'s are plotted as a function of the ZIF densities \footnote{Densities of crystals are based on crystallographic densities while those of glasses are taken from MD simulations. All are in qualitative agreement with previous pycnometric measurements from the literature~\cite{refid197Bennett2016}.} (Fig.~\ref{fig3}), we observe that the two amorphous phases (HDA and glass) feature lower $E_{\text{BP}}$ compared to the crystal from which each of them was formed (ZIF-4 and ZIF-zni, respectively). Together, these observations indicate that the boson-peak evolution cannot be described by density alone and must also reflect changes in structural order/disorder. Microscopically we infer that the local tetrahedral structure (Fig.~\ref{fig1}a) is maintained but that changes in longer-range connectivity order and compaction may impact 
%the local order and hence 
the degree and extent of disorder~\cite{bode2025defect,madsen2020ultrahigh}. 

 Now, to understand if the vibrations governing the BP have a similar microscopic origin in the ZIF phases we use the built atomistic models of the crystals~\cite{lehnert1980darstellung,Park2006ExceptionalFrameworks} and amorphous phases to compute the 2$^\text{nd}$ order force constants using the finite displacement method, before computing the phonon eigenvectors near $E_{\text{BP}}$ in each phase ($1.1-1.8$~meV). We provide examples of such eigenvectors near the experimentally observed $E_{\text{BP}}$ in Fig. S12 in the SM~\cite{SM2025} and find that the displacement eigenvectors associated with the BP in all of the ZIFs feature high delocalization but not a clearly defined acoustic or optical nature. That is, eigenvectors resemble vortex-like features, mimicking what has previously been found in other simulated glasses~\cite{refid133Hu2022,schirmacher2025internal} pointing towards a vibrationally similar origin of the BP in the ZIF polymorphs.

\begin{figure}[!htb]
\includegraphics[width=0.47\textwidth]{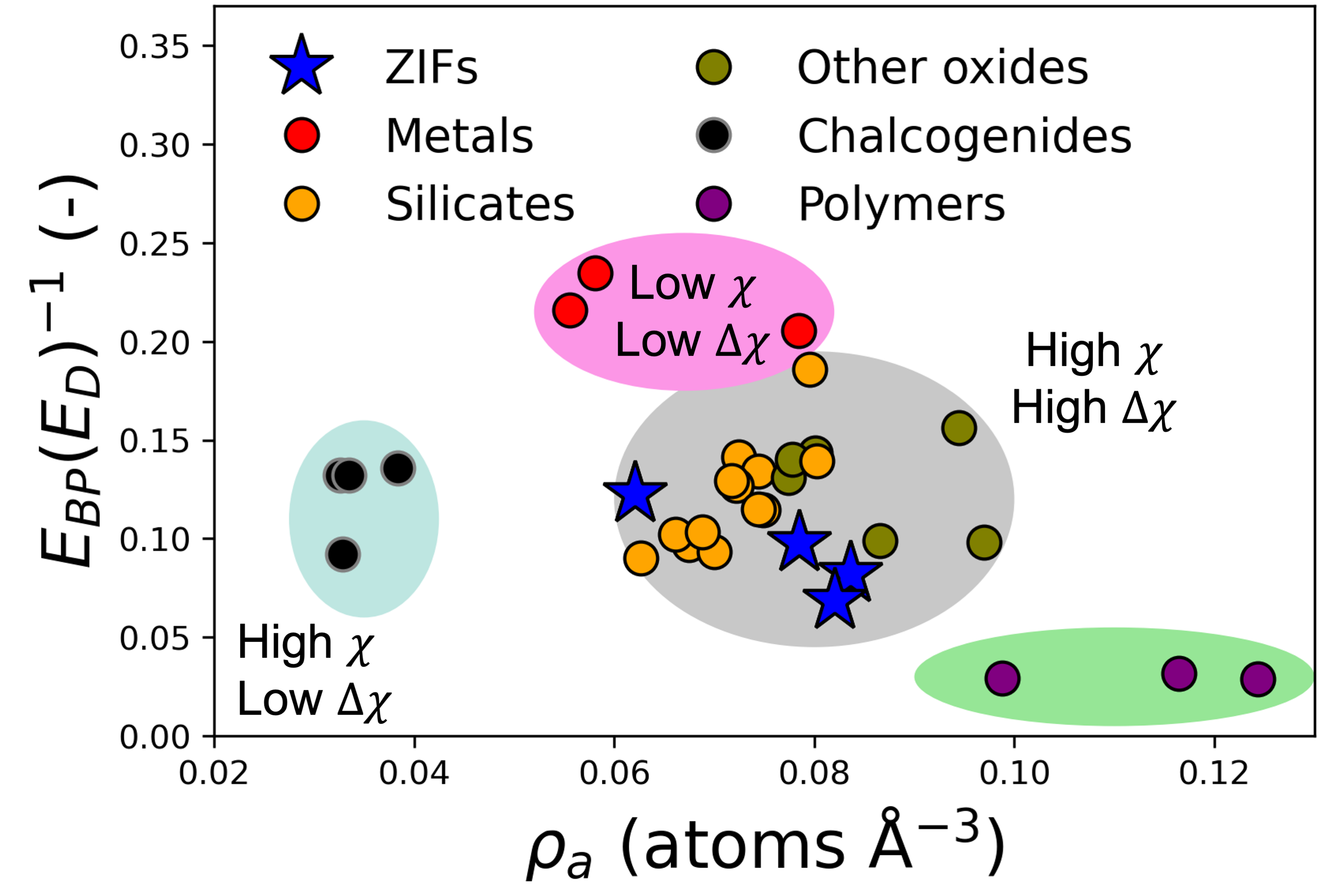}
\caption{\label{fig4} Compilation of the boson peak energy normalized by the Debye energy ($E_\text{BP} E_{\text{D}}^{-1}$) as a function of the atomic number density ($\rho_a$) in various material families. Data for the non-ZIF materials are taken from Refs.~\cite{Chumakov2014,wang2012elastic,eSawamura2018,aSawamura2018,qOta1978,de2018lateral,mazurin1983handbook,fPan2021}. Error bars of the ZIFs are smaller than the size of the symbols.}
\end{figure}

Next, we use MD simulations to estimate the Debye energies, $E_{\text{D}}$, as~\cite{niss2007influence,Chumakov2014},

\begin{equation}
    E_{\text{D}}=(6\pi^2 \hbar^3 \rho_a v_\text{D}^3)^{1/3},
\end{equation}

where $v_\text{D}$ is the Debye speed of sound given as $v_\text{D}=((1/v_\text{L}^3+2/v_\text{T}^3)/3)^{-1/3}$ (see Methods~\cite{SM2025}) and $\rho_a$ is the atomic number density. This allows us to test the zero-energy limit following $\lim_{E \to 0} g(E)/E^2=3/E_{\text{D}}^3 $. For the ZIFs we find the Debye-level to be much above the recorded $g(E)$, likely due to the large number of optical modes in the ZIFs (<1\% of modes are acoustic based on how the crystalline unit cells contain several hundred atoms).

We then perform a normalization as $E_{\text{BP}} (E_{\text{D}})^{-1}$). We plot  $E_{\text{BP}} (E_{\text{D}})^{-1}$ of six different materials families, namely ZIFs (blue), metals (red), silicates (orange), other oxides (green), chalcogenides (black), and polymers (purple) as a function of the atom number density ($\rho_a$) in Fig.~\ref{fig4}. Such normalization has previously been shown to provide estimates of $E_{\text{BP}} (E_{\text{D}})^{-1}) \simeq  0.15$ for a wide range of systems~\cite{sRuffl2008,monaco2009anomalous,baldi2009connection}.
We find the different glass families to separate into different regions. Metals feature relatively atomic number density as well as high $E_{\text{BP}} (E_{\text{D}})^{-1}$ value (pink area). This compares to network-forming solids (chalcogenides, oxides, and the ZIFs) which feature $E_{\text{BP}} (E_{\text{D}})^{-1}$-values in the range of $\sim$0.10-0.15. Chalcogenides (turquoise area) also group in a well-defined region of the plot, while oxides and the ZIF polymorphs also group separately. 

The clustering of materials into four distinct regions suggests a connection between boson-peak scaling and the underlying bonding properties. That is, metals feature high coordination numbers, low electronegativity ($\chi$) and low electronegativity differences ($\Delta \chi$) (Fig.~\ref{fig4}). On the other hand, polymers feature a mixture of high covalency in their backbones but relatively weak cohesive forces between chains. Distinctively, network glasses split into two distinct regions. Specifically, chalcogenides feature low $\Delta \chi$ between nearest framework-forming neighbors, contributing to a high degree of covalency but low packing density~\cite{micoulaut2016relaxation}. In contrast, oxides (orange and green points in Fig.~\ref{fig4}) have strongly connected networks driven by large $\chi$ for the network forming atoms and a relatively large $\Delta \chi$, creating a high degree of ionocovalency in local bonding thereby inducing higher packing densities~\cite{micoulaut2016relaxation}. Interestingly, we observe that the ZIF polymorphs behave similarly to network-glasses. That is, the $E_{\text{BP}} (E_{\text{D}})^{-1}$-ratio of ZIFs is similar to that of chalcogenides and oxides while the atomic number densities of ZIFs span the range of known oxide glasses. 
%This $\Delta\chi$ aligns well with how 
We also emphasize that $\Delta\chi$ of the framework-forming bond in ZIFs ($\Delta\chi_{\text{N-Zn}}\simeq 1.4$) is close to that of the basic building block of oxides ($\Delta\chi_{\text{O-Si}}\simeq 1.5$). These results reveal a striking vibrational similarity between ZIFs and inorganic network glasses despite their markedly different chemistries.

\begin{figure}[!htb]
\includegraphics[width=0.47\textwidth]{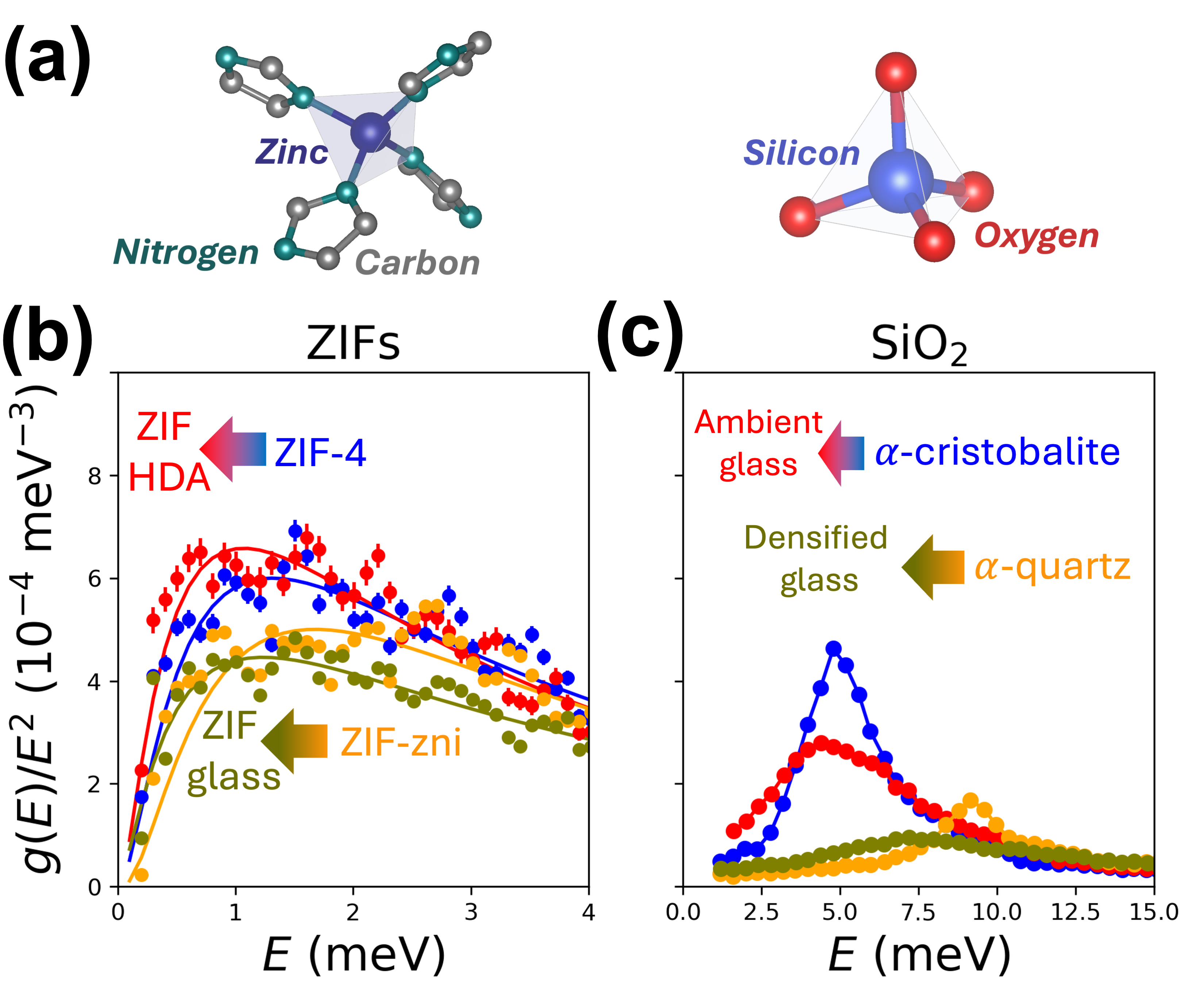}
\caption{\label{fig5} (a) Structure and (b,c) low frequency reduced x-ray-generalized vibrational density of states ($g(E)/ E^2$) from NRAIXS measurements of (b) ZIF- and (c) SiO$_2$-based structures. Data for the non-ZIF materials are from Ref.~\cite{Chumakov2014}. Arrows indicate direction of shift of $E_{\text{BP}}$. Error bars in (b) indicate $\pm 1$SD.}
\end{figure}

Now, to further assess the impact of network connectivity and local chemistry on the BP, we compare previous NRAIXS measurements of four SiO$_2$ polymorphs ($\alpha$-cristobalite, ambient glass, $\alpha$-quartz, densified glass)~\cite{Chumakov2014} with the studied ZIF polymorphs. Notably, this provides direct comparison between related systems of crystals and glasses which: (i) share a similar tetrahedral-building unit (Fig.~\ref{fig5}a); (ii) have significant differences in the building-block chemistries; and (iii) undergo broadly similar disorder/density changes. Comparing the low-density crystal$\rightarrow$glass of ZIF-4$\rightarrow$ZIF HDA transformation to the $\alpha$-cristobalite$\rightarrow$ambient glass transformation (Fig.~\ref{fig5}b,c, normalized by $E_{\text{D}}$ in Fig.~S13~\cite{SM2025}), we observe a similar relative decrease in $E_{\text{BP}}$ of $\Delta E_{\text{BP}}\sim10-15\%$. Similarly, by comparing the higher-density ZIF-zni$\rightarrow$ZIF glass and $\alpha$-quartz$\rightarrow$densified glass transitions, we observe a decrease of $\Delta E_{\text{BP}}\sim20-30\%$. The observation of a similar evolution of the BP in oxide and MOF tetrahedral networks reveals how, in addition to short-range order, medium-range network connectivity is a key factor governing boson peak behavior across chemically distinct solids.

In summary, using x-ray and neutron scattering in combination with computational methods, we investigated the vibrational characteristics of four metal-organic framework ZIF polymorphs with varying degrees of disorder (amorphous and crystalline) and density. We show that the boson-peak evolution reflects the combined influence of density and structural disorder. Further, we provide experimental evidence that MOFs are vibrationally equivalent to other known network-forming glasses, such as oxides. Our findings reveal a surprising degree of vibrational similarity across chemically distinct tetrahedral networks and provide new insight into the atomistic origin of the boson peak.

\section*{Notes}
The authors declare that they have no competing interests.

\section*{Acknowledgments}
We thank Ilya Kupenko and Serguy Yaroslavtsev for their practical assistance and Mr. Jean-Philippe Celse for technical assistance during our beamtime at ESRF's ID14 beamline as well as A. I. Chumakov for valuable comments and suggestions for the present work. We also thank Alexei Bossak for assistance during our beamtime at ESRF's ID28 beamline. We acknowledge the Science and Technology Facilities Council (STFC) for access to neutron beamtime (experiment no. 2410085) at ISIS, and also for the provision of sample preparation at the MARI facilities. We acknowledge the European Synchrotron Radiation Facility (ESRF) for provision of synchrotron radiation facilities under proposal number HC-5989 at beamlines ID14 and ID28. S.S.S, P.R., J.A.F., and M.H.H. acknowledge the Danish Agency for Science, Technology, and Innovation for travel funding through DanScatt and Aalborg University for computing resources from CLAAUDIA. K.T. acknowledges support from the Novo Nordisk Foundation (NNF23OC0087524). M.M.S. acknowledges support from the European Union (ERC, NewGLASS, 101044664) and Carlsberg Foundation (CF23-0958). G.M. acknowledges support from the European Union (ERC, GLAXES, 101053167). Views and opinions expressed are however, those of the author(s) only and do not necessarily reflect those of the European Union or the European Research Council. Neither the European Union nor the granting authority can be held responsible for them.

%\clearpage
\section*{REFERENCES}
\bibliography{ref}

\clearpage
\onecolumngrid
\pagenumbering{gobble}

\foreach \n in {1,...,26}{%
    \begin{center}
        \includegraphics[
            page=\n,
            width=\textwidth,
            height=1\textheight,
            keepaspectratio
        ]{SM.pdf}
    \end{center}
    \clearpage
}

\end{document}